%% file: main.tex
\documentclass[twoside,leqno,twocolumn]{article}

\usepackage{siamproceedings}

\usepackage[utf8]{inputenc}
\usepackage{algorithm}
\PassOptionsToPackage{noend}{algpseudocode}
\usepackage{algpseudocode}
\usepackage{amsmath,amssymb,amsfonts}
\usepackage{tcolorbox}
\usepackage{fullpage}
\usepackage{hyperref}
\usepackage{tikz}
\usepackage{pifont}
\usepackage{xcolor}
\usepackage{mathtools}
\usepackage{booktabs}
\usepackage{float}

\usepackage{caption}
\usepackage{graphicx}

\DeclarePairedDelimiter{\abs}{\lvert}{\rvert}

\algnewcommand\algorithmiccontinue{\textbf{continue}}
\algnewcommand\Continue{\algorithmiccontinue{} }

\theoremstyle{definition}

\theoremstyle{remark}

\newcommand{\cm}{\textcolor{green!50!black}{\ding{51}}}
\newcommand{\x}{\textcolor{red!80!black}{\ding{55}}}

\title{Giving Sublinear Matching Algorithms a Reality Check}
\date{}
\author{%
  Dominick Banasik\thanks{Rochester Institute of Technology. \texttt{db5335@rit.edu}.}%
  \qquad
  Alexander Bhalla\thanks{Rochester Institute of Technology. \texttt{akb5176@rit.edu}.}%
  \qquad
  Varsha Dani\thanks{Rochester Institute of Technology. \texttt{varsha.dani@rit.edu}.}%
  \qquad
  Thomas P. Hayes\thanks{University at Buffalo. \texttt{thayes2@buffalo.edu}.}%
  \\[0.15em]
  Yixiao Huang\thanks{University at Buffalo. \texttt{yixiaohu@buffalo.edu}.}%
  \qquad
  Jimmy Li\thanks{Rochester Institute of Technology. \texttt{jl5899@rit.edu}.}%
  \qquad
  Seth Pettie\thanks{University of Michigan. \texttt{pettie@umich.edu}.}%
  \qquad
  Yongrui Yu\thanks{University of Michigan. \texttt{yongrui@umich.edu}.}%
}

\begin{document}

\onecolumn
\maketitle
\begin{abstract}
    Motivated by recent progress in algorithms for finding large cardinality matchings--- 
    in particular, the sublinear-time randomized matching algorithms of Goel, Kapralov, and Khanna~\cite{gkk}
    for bipartite regular graphs, and its extension by Dani and Hayes~\cite{dani2025sublinear}
    to general regular graphs---we 
    implemented several well-known matching algorithms on a single hardware platform, and measured their performances on several different classes of graphs. 
    
    Our goals were to help understand the practical differences between the algorithms in question, and also to explore the possibility that some of the algorithms outperform their theoretical guarantees on particular classes of graphs. We also explore the degree to which randomized algorithms for maximum cardinality matching outperform deterministic ones, and try to identify their current limitations.

\end{abstract}
\twocolumn

\clearpage

\setcounter{page}{1}
\section{Introduction}

The problem of finding a maximum cardinality matching in a given graph has a long and illustrious history.  Breakthroughs in matching theory have coincided with fundamental conceptual advances, such as the introduction of the classes $P$~\cite{edmonds1965paths} and $\#P$~\cite{Valiant79}, and some of the earliest characterizations of optimality in terms of primal and dual versions of a problem~\cite{Ollivier09,Ollivier09b,Konig31,Egervary31,Kuhn55b,Tutte47,Berge57}.
It is perhaps to be expected, therefore, that there are quite a few different algorithms to solve this problem, that differ in non-trivial ways. 

Indeed, the problem of maximum cardinality matching remains an active area of research, with the introduction of several new algorithms in the last decade or two~\cite{gkk,dani2025sublinear,gabow2017weighted}.

With such a profusion of algorithms, it can be tricky to know which one is the most appropriate to use in a particular setting.  This is exacerbated by some inherent limitations in our theoretical understanding of these algorithms.  For instance, 
some of the algorithms have been analyzed under particular assumptions, or in particular computational models, which differ from each other, making apples-to-apples comparison difficult.  Furthermore, the real-world performance of some algorithms may be better than the worst-case theoretical analysis might suggest.  For example, 
the sublinear algorithm of Dani and Hayes~\cite{dani2025sublinear} is presented for a certain oracle model, and its performance was only analyzed for 
matchings whose size is below a certain fraction of the vertices.

In an attempt to help fill in some of these gaps, we implemented several of these graph algorithms and tested their performance on several qualitatively different graph classes. 
Our main aims were three-fold: 
\begin{enumerate}
    \item to facilitate direct comparison of these algorithms by testing them on the same input data on the same hardware,
    \item to see how closely their real-world performance matches the best known theoretical guarantees, and
    \item to compare the algorithms' performances on different types of graphs, and try to identify features of these classes that are relevant to the running times.
\end{enumerate}

Towards these goals, we selected representatives of a few different classes of algorithms for our tests.
It has not been our intention to comprehensively test all matching algorithms, and there are some 
notable absences from our list.  Similarly, we
chose a few different types of graphs, on which to attempt a comprehensive test of the algorithms' performances.

\subsection{Extended Applicability of Sublinear Algorithms}

The recent work of Dani and Hayes~\cite{dani2025sublinear}, building upon previous work by Goel \emph{et al}~\cite{gkk}, gave an $O(n \log n)$ algorithm for finding matchings of size at least
$\frac{n}{2}(1 - \frac{1}{d+1})$ in $d$-regular graphs.  One question left open by their work was whether the same algorithm can be applied more generally, and in particular to random graphs.  

One contribution of the present experimental work is to test this algorithm in two additional contexts:
\begin{itemize}
    \item on $d$-regular random graphs, and
    \item on random graphs in the $G(n,p)$ model, which are not regular, except in an approximate sense
\end{itemize}

In both cases, we sought to test whether the algorithm was able to find larger matchings than the $(1 - \frac{1}{d+1})$ guarantee from~\cite{dani2025sublinear}, and in particular, perfect matchings, which are known to exist for such graphs.

Additionally, in~\cite{dani2025sublinear},  examples of ($d$-regular graph, non-maximal matching) pairs were discussed, for which their algorithm would take exponential time to find the next augmenting path.
This left open the question of whether there
exists a $d$-regular graph for which, starting from the empty matching, the running time of the Dani--Hayes algorithm blows up exponentially, in practice.  Towards this end, we present a construction of a candidate example of such a graph, and some test results that indicate it is indeed hard in practice.

\subsection{Preliminaries}

A \textit{matching} $M \subseteq E$ on an undirected graph $G = (V, E)$ is a set of edges such that for any two edges $\{v_1, v_2\},\{w_1, w_2\} \in M$, $\{v_1, v_2\} \cap \{w_1, w_2\} = \emptyset$, i.e., no edge in $M$ shares a vertex with any other edge in $M$. A \textit{maximum cardinality matching} $M$ on a graph $G$ is a matching such that for any other matching $M'$ on $G$, $|M| \ge |M'|$, i.e., the largest possible matching on $G$. A \textit{perfect matching} is a matching of size $n/2$, i.e., every vertex is matched.

An \textit{augmenting path} is a vertex sequence $v_0, v_1, \dots, v_l$ where $e = (v_{i-1}, v_i) \in E$ for all $i \ge 1$, $e \in M$ for all even $i$, and both $v_0$ and $v_l$ are unmatched in $M$. Such a path can be used to increase the size of a matching by one, by swapping matching and non-matching edges along the path. Most matching algorithms operate by repeatedly finding augmenting paths. 


\subsection{Related Work}

Several efforts have been made to engineer fast algorithms for general and bipartite graphs. Huang and Stein~\cite{huangSteinMV} modify the Micali-Vazirani algorithm~\cite{micaliVazirani1980matching} and show empirical improvements in performance. Their first modification is ``seeding'' the algorithm with a maximal matching, which intuitively should speed up the algorithm because fewer augmenting paths are required. They also maintain partially grown search trees across iterations rather than resetting them. In some sparse graphs, their results indicate asymptotic improvements. However, there are graphs for which their modified algorithm has the worst-case $O(m \sqrt{n})$ time complexity given an adversarially planted matching.

Ansaripour, Danaei, and Mehlhorn~\cite{ansaripour2024gabowscardinalitymatchingalgorithm} implement and compare Gabow's $O(m \sqrt{n})$-time algorithm~\cite{gabow2017weighted} with LEDA~\cite{mehlhorn1999leda} implementations of the $O(m n)$-time algorithm of Gabow~\cite{gabow76} and Tarjan~\cite{tarjan1983data}. Their results support the expectation that Gabow's $O(m \sqrt n)$-time algorithm should outperform the other, even with the heuristic of Kececioglu and Pecqueur~\cite{Kececioglu1998ComputingMM}. The empirical running times are worse than the theory suggests, although this is explained by expensive memory access times. The operation counts, however, match the theory nicely. They also compare both algorithms on sparse random graphs and find that both run in near-linear time. A recent algorithm of Mehlhorn and Nobahari~\cite{mehlhorn2026gabowsosqrtnmmaximumcardinality} achieves the same $O(m \sqrt n)$ time complexity and is shown to have the same experimental performance as Gabow's $O(m \sqrt n)$-time algorithm on the same families of graphs tested in~\cite{ansaripour2024gabowscardinalitymatchingalgorithm}.

Panagiotas and U\c{c}ar~\cite{panagiotasUcarBipartite} propose heuristics for finding nearly maximum matchings in general bipartite graphs. By assigning weights to the edges so that each vertex is incident to edges whose weights sum to approximately one, they adapt algorithms based on sampling random neighbors~\cite{karp2OutBipartite} and taking random walks~\cite{gkk}, both of which find perfect matchings. Applied to general bipartite graphs, they obtain matchings 95--99\% as large as maximum matchings. They also report performance improvements when maximum matching algorithms are run using these ``seeded'' matchings.

\subsection{Code Availability}

Our software is open-source and publicly available at the following URL: \url{https://anonymous.4open.science/r/graph-matching-research-E720} 

\section{Algorithms}

In this section we briefly describe the various algorithms for finding matchings that we tested experimentally (\ref{sec:edmonds}--\ref{sec:Dani--Hayes}), as well as some others. 

\input{algtable}

\subsection{Edmonds}~\label{sec:edmonds}
Edmonds' algorithm~\cite{edmonds1965paths} was the first polynomial-time algorithm for maximum-cardinality matching in general graphs. The algorithm searches repeatedly for augmenting paths with respect to the current matching. Blossoms, i.e., odd cycles of alternating free and matching edges, with one node incident to two free edges, called the base, are absent from bipartite graphs and prevent bipartite algorithms from generalizing to general graphs. Edmonds' key idea was to shrink blossoms into super nodes, preserving the existence of augmenting paths. Edmonds' algorithm guarantees an exact maximum matching in $O(mn^2)$ time.

\subsection{Hopcroft-Karp}

Hopcroft and Karp~\cite{hopcroft1973maximum}, and independently, Karzanov~\cite{karzanov1973exact}, gave the first maximum-matching algorithm to achieve $O(m\sqrt n)$ running time on bipartite graphs, an improvement over the previous best upper bound of $O(mn)$~\cite{kuhnhungarian,edmkarp}.  The algorithm runs for a total of $O(\sqrt{n})$ phases.  In each phase, the matching is augmented using a maximal set of pairwise 
disjoint shortest augmenting paths, which can be found in $O(m)$ time by an efficient search.

\subsection{Gabow}
Gabow's algorithm~\cite{gabow2017weighted} combines the Edmonds' blossom shrinking and the idea of dual adjustments, finds a maximum cardinality matching in $O(m \sqrt{n})$ time.  In each of its $O(\sqrt n)$ iterations, it finds all disjoint augmenting paths of the shortest length and uses them to augment the matching in $O(m+n)$ time.
The algorithm is closely related to the Micali--Vazirani \(O(m\sqrt n)\)-time matching algorithm~\cite{micaliVazirani1980matching}, but Gabow's presentation gives a more accessible proof by leveraging the established theory of weighted matching.

\subsection{Yuster}

On regular graphs or almost regular graphs, Yuster's algorithm~\cite{yuster2013regularMatching} recursively reduces the degree of the graph until the largest degree is at most $\sqrt n$. Its main idea is to construct a sequence of spanning subgraphs \(G_0, G_1,\ldots,G_t\), where \(G_0\) is the input graph and each \(G_i\) has roughly half the maximum degree of \(G_{i-1}\). This is done by computing an Euler tour and keeping only odd/even step edges, which approximately halves the degrees while preserving almost-regularity. The algorithm first computes a maximum matching in the sparse final graph \(G_t\) using a standard $O(m\sqrt n)$ general-graph matching algorithm, and then works bottom-up: when moving from \(G_i\) back to \(G_{i-1}\), it augments the current matching until it becomes maximum in the larger graph, with $O(m)$ time per augmentation. The analysis shows that only relatively few augmentations are needed at each level, so the total running time is \(O(rn^2 \log n)\), where $r$ is a strict upper bound on the difference between the maximum and minimum degree of the vertices in the graph, and hence \(O(n^2 \log n)\) in the regular case.

\subsection{Goel--Kapralov--Khanna}

While most matching algorithms search for augmenting paths by exploring multiple branches in parallel (similar to breadth-first search), Goel, Kapralov, and Khanna~\cite{gkk} explored the possibility of instead finding augmenting paths by taking random walks through the graph (similar to randomized depth-first search). They proposed an algorithm that finds perfect matchings in bipartite regular graphs using this approach in $O(n \log{n})$ time with high probability. 
Note that, when $d = \omega(\log n)$, this runnning time is \emph{sublinear} in the size of the graph.  

We note that, in order to accurately measure the running time of a sublinear algorithm like this one, 
it was important to avoid copying the graph during the algorithm.  
The algorithm needs to request random neighbors of a given vertex.
 We represented our graphs internally using sorted adjacency lists, which allows this operation to
 be implemented in constant time.

\subsection{Dani--Hayes} \label{sec:Dani--Hayes}

Extending the algorithm of Goel, Kapralov, and Khanna~\cite{gkk} to non-bipartite regular graphs requires handling the possibility of encountering odd cycles without first knowing that they are odd, as evaluating the parity of the cycle costs significant runtime that a sublinear algorithm likely cannot afford. Dani and Hayes~\cite{dani2025sublinear} developed a matching algorithm capable of pruning and repairing both odd and even cycles on the random alternating local path as they appear, which operates on general $d$-regular graphs. However, the algorithm is only guaranteed to find matchings up to a $1 - \frac {1} {d + 1}$ approximation threshold in $O(n \log{n})$ time, not necessarily maximum matchings, and Dani and Hayes also gave a counterexample illustrating that any algorithm guaranteed to find larger matchings must require $\Omega(dn)$ time.

The \texttt{Fair\_Matching} algorithm proposed by Assadi~\cite{assadi2025faster} is closely related to the Dani--Hayes algorithm.

We note that, in addition to the same type of random neighbor queries made by the Goel--Kapralov--Khanna algorithm, the Dani--Hayes algorithm also needs to be able to check for the presence of specific edges.  Since we implemented
our graphs as sorted adjacency lists, specific neighbors can be checked for by running binary search on the neighbor list for the vertex in question, in $O(\log d)$ time.  Although this is a relatively expensive operation, compared to random neighbor generation, it is also needed relatively infrequently.

\subsection{Omitted Algorithms}

We mention a couple of significant algorithms that we did not include in our tests, due to time and resource limitations.  They might be good candidates for similar investigations in the future. 

Micali and Vazirani~\cite{micaliVazirani1980matching} gave the first maximum matching algorithm to achieve $O(m \sqrt{n})$ running time in general graphs. The idea behind their algorithm is similar to that of Hopcroft-Karp, although there is additional difficulty in implementing a single phase in linear time because of odd cycles. This remains the best known running time for maximum cardinality matching in general graphs.

Nenadov, Steger, and Su~\cite{nenadovHamCycle} design an algorithm for finding perfect matchings in random graphs in $O(n)$ time, with high probability, as long as $p \ge \frac{C\log n}{n}$. Unlike the matching algorithms described above, which grow matchings by finding augmenting paths, their algorithm partitions the vertices into two sets and queries random neighbors from the other set. When the query returns an edge connecting a free and a matched vertex, they become matched, and the previously matched edge is removed. When the query returns an edge connecting two free vertices, the matching grows.

\section{Data Collection}

\subsection{Test Environment}

We developed a custom test framework written in modern Java to ensure the portability and reproducibility of our results. The test framework was designed to collect timeseries data from algorithms while they are running with minimal interruptions. Graphs are held in memory and represented by an adjacency list backed by hash sets to ensure all queries run in constant time.

Algorithm runs were executed on a Linux server with a dual-socket Intel Xeon E5-2650 v4 clocked at 2.20GHz, with up to 120 gigabytes of system memory available to accommodate large graphs. Each algorithm was run on all classes of graphs that it is designed for; algorithms that inherently require inputs to be bipartite were only run on bipartite graphs. Additionally, algorithms that are known to perform well on $d$-regular were pushed to test performance on random graphs, which are irregular but have concentrated degrees.


To ensure consistency in the results, each algorithm was run five times per applicable input graph. Each algorithm had a 1-hour timeout applied per run, as well as a separate 10-minute timeout that reset each time the algorithm found an augmenting path. For algorithms that perform significant work before finding any augmenting paths, this per-path timeout was extended if needed. Results that timed out without finding a maximum matching are shown as N/A in data tables and excluded from charts.

In Section \ref{sec:advperf}, we narrow our focus to an adversarial graph class. These experiments
used Temurin OpenJDK~25 on a 10-core Apple M4 with 32 gigabytes of memory and were run with a $300$-second timeout. Again, for consistency, we repeat each algorithm five times on each input graph.

\subsection{Input Graphs}
\label{sec:input-graph}

\input{configmodelalgo}

\begin{table}[t!]
    \centering
    \caption{A summary of which algorithms were tested on which input graphs (\cm~denotes yes, \x~denotes no). Goel--Kapralov--Khanna and Hopcroft-Karp are designed for bipartite graphs, so they were not tested on the other graph classes.}
    \label{tab:which-alg-which-graph}
    \resizebox{0.95\columnwidth}{!}{\begin{tabular}{@{}lccc@{}}
        \toprule
        Algorithm & Biregular? & Erd\H{o}s-R\'enyi? & Random Regular? \\
        \midrule
        Dani--Hayes & \cm & \cm & \cm \\
        Goel et al. & \cm & \x & \x \\
        Hopcroft-Karp & \cm & \x & \x \\
        Gabow & \cm & \cm & \cm \\
        Edmonds & \cm & \cm & \cm \\
        Yuster & \cm & \cm & \cm \\
        \bottomrule
    \end{tabular}}
\end{table}

Our framework is capable of generating various synthetic graphs, including Erd\H{o}s-R\'enyi random graphs, bipartite random regular graphs, and general random regular graphs, each with their own tunable parameters. This functionality was used to generate the input data for each of the corresponding tests. The framework also has the capability to generate graphs of other types or specific degree distributions, but this was not used in any of our tests.

Of particular note is the method the framework uses to generate graphs with specific degree distributions, which is derived from the configuration model. However, the configuration model allows for the possibility of duplicate edges and self-loops; therefore, we augment it with extra logic to iteratively remove these conflicts, described below in Algorithm~\ref{alg:cap}. A similar method is used when the output is required to be bipartite.

We work with three primary classes of graphs: random bipartite $d$-regular graphs, random non-bipartite $d$-regular graphs, and Erd\H{o}s-R\'enyi random graphs with $p=\frac{d}{n}$. Table~\ref{tab:which-alg-which-graph} indicates which algorithms were run on which of these primary classes. Within each class, we generated graphs of three subclasses based on the expected degree $d$: ``degree3'' where $d=3$, ``log2'' where $d=\log_2{n}$, and ``sqrt'' where $d=\sqrt{n}$. We start at $n=10$ and successively scale by a factor of 10 until at least $n=10^6$; certain subclasses were able to be extended further to $n=10^7$ or $n=10^8$. Five graphs per size per subclass were generated and the same graphs were given as input to all algorithms.

\section{Experimental Results}

\subsection{Running Times}

\begin{figure*}[t]
    \centering
    \includegraphics[width=0.8\textwidth, height = 0.4\textheight]{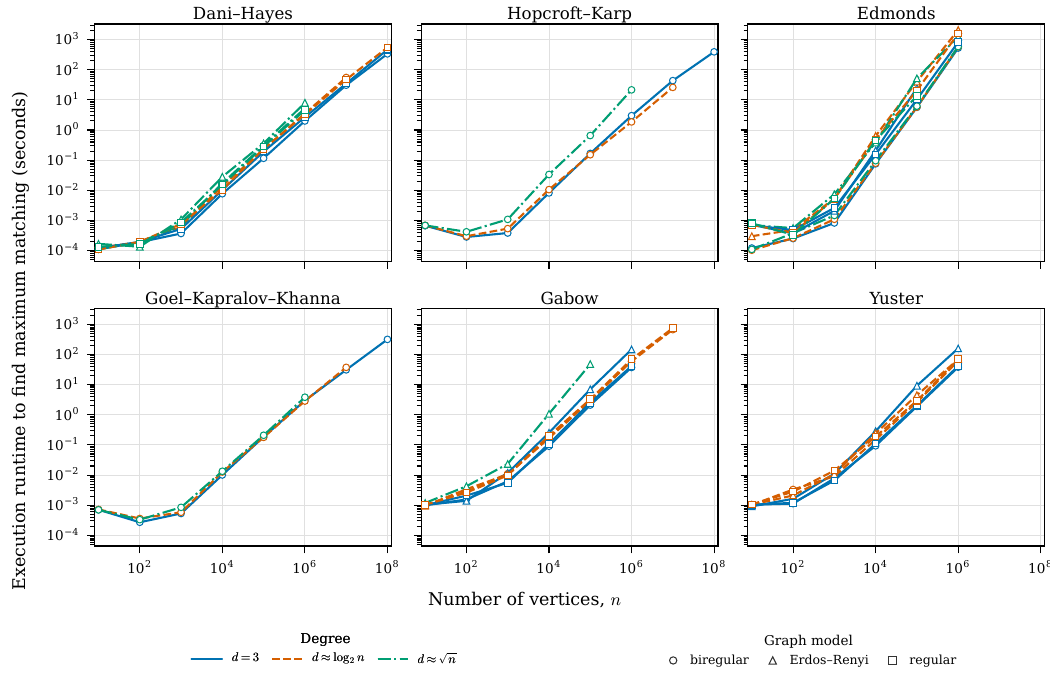}
    \caption{Execution runtime to find a maximum matching on input graphs.
    For each run, the reported quantity is the execution runtime to find all augmenting paths,
    excluding any data collection overhead.
    Each plotted point is the median execution time of up to 25 runs on a particular graph size. 
    }
    \label{fig:runtime}
\end{figure*}

\begin{figure*}[t]
    \centering
    \includegraphics[width=0.8\textwidth, height = 0.3\textheight]{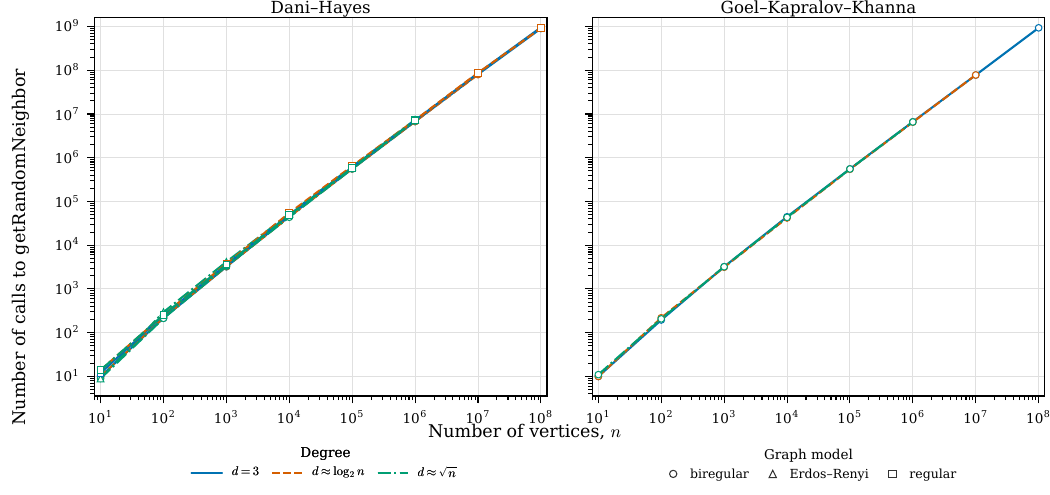}
    \caption{
    Number of random neighbors queried on input graph by the two randomized algorithms.
    For each run, the reported quantity is the total number of random neighbor queries each algorithm made.
    Each plotted point is the median number of queries of up to 25 runs on a particular graph size.
    }
    \label{fig:get_random_neighbor}
\end{figure*}

We begin by looking at the execution times that algorithms required to compute a maximum matching on a $d$-regular bipartite graph (as this is the only category supported by all algorithms). For the four algorithms that work on non-bipartite graphs, we also looked at the execution times on random $d$-regular graphs and Erd\H{o}s-R\'enyi graphs. The results are presented in Figure \ref{fig:runtime}. Even though Dani--Hayes was only proven to efficiently find matchings of size $\left(1-\frac{1}{d+1}\right)\frac{n}{2}$ in $d$-regular graphs, in fact
    it was consistently among the best-performing algorithms for finding maximum matchings in all tested scenarios.
    It matched the runtime of Goel--Kapralov--Khanna despite also handling odd cycles on non-bipartite graphs; this is further reinforced by \ref{fig:get_random_neighbor}, which shows that the number of random neighbor queries is largely unchanged even when handling odd cycles. Both randomized algorithms showed performance equivalent to Hopcroft-Karp, the fastest deterministic contender, and on non-bipartite graphs the randomized algorithms clearly outperformed all deterministic algorithms.

\subsection{Maximum Path Length}

The length of the longest augmenting path used throughout the execution of the algorithms is of interest, since it upper bounds the number of iterations of Hopcroft-Karp~\cite{hopcroft1973maximum}, Micali-Vazirani~\cite{micaliVazirani1980matching} and Gabow's~\cite{gabow2017weighted} algorithms.  

\begin{figure*}[t]
    \centering
    \includegraphics[width=0.8\textwidth, height = 0.4\textheight]{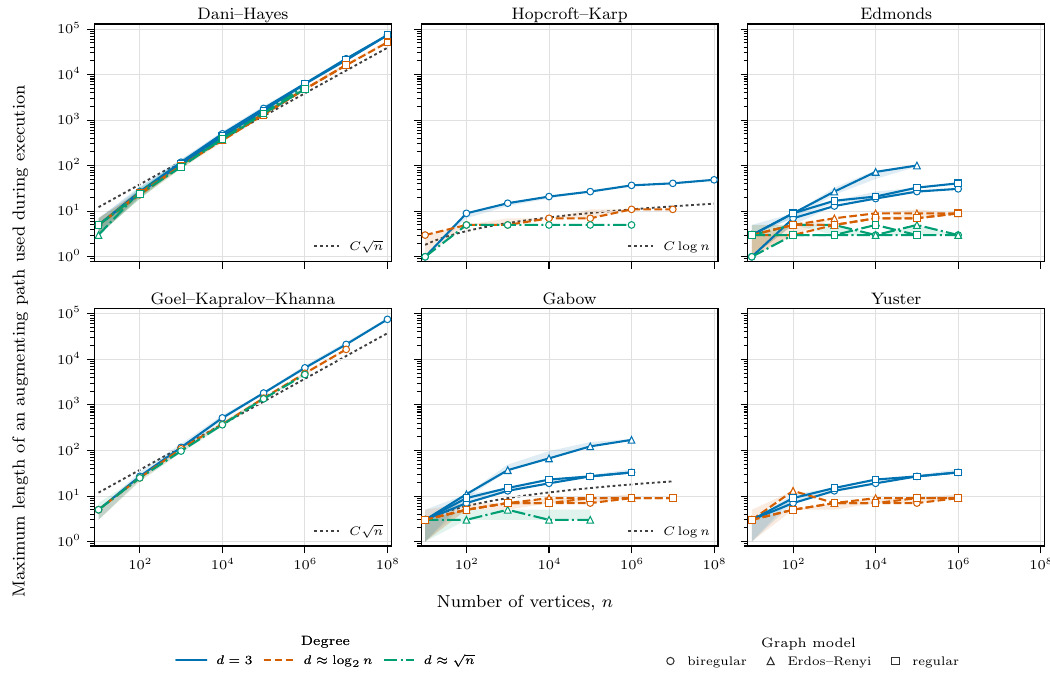}
    \caption{Maximum length of an augmenting path used during execution.
    For each run, the reported quantity is the maximum over all augmenting
    paths used by the algorithm. Points show medians across runs, and shaded
    regions show interquartile ranges. The black reference curves show
    $C\sqrt{n}$ or $C\log n$ growth where applicable.}
    \label{fig:longest-augmenting-path}
\end{figure*}

Here, we look at that length in the execution of the algorithms we implemented. The results are presented in Figure \ref{fig:longest-augmenting-path}. We use a curve fit to showcase the order of the trend of growth for each algorithm, and they are present in Appendix \ref{apd:curvefitres}.

Note that:
\begin{itemize}
    \item The randomized algorithms, Dani--Hayes and Goel--Kapralov--Khanna, feature $\Theta(\sqrt n)$ lengths for their longest augmenting paths on the graph types applicable to them. Note that the result holds for Dani--Hayes even on graphs that are not strictly regular (Erd\H{o}s-R\'enyi graphs with expected degree $\sqrt n$).
    \item The trend of growth of Gabow and Hopcroft-Karp for graph classes is approximately $O(\log n)$.
    \item Though Edmonds' algorithm does not look for the shortest augmenting path in each search, it displays a pattern similar to Gabow, but with poorer curve fit quality.
\end{itemize}

\begin{figure*}[t!h]
    \centering
    \includegraphics[width=0.8\textwidth]{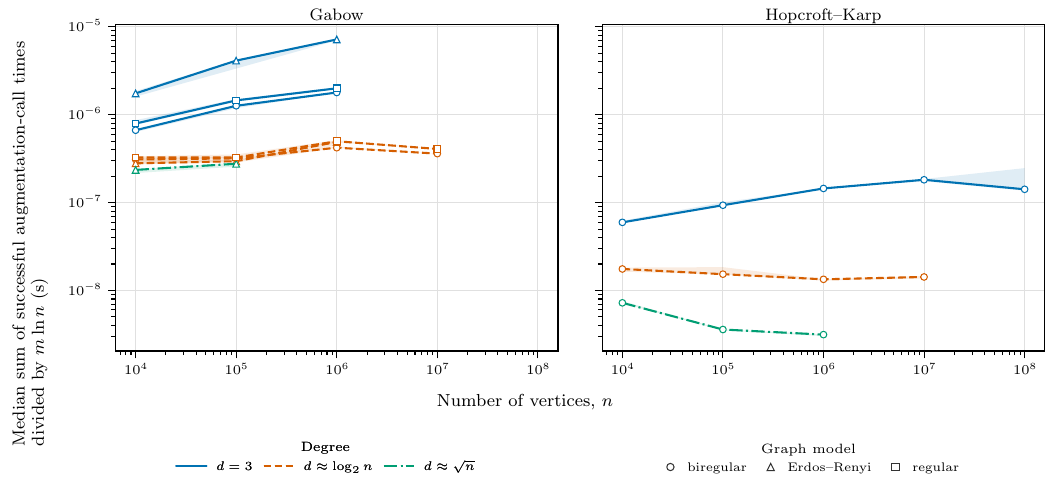}
    \caption{Runtime of Gabow and Hopcroft--Karp normalized by $m\ln n$. For each run, the times of all successful augmentation calls are summed, and the resulting total is divided by $m\ln n$. Points show medians across graph instances, and shaded regions show interquartile ranges. Only completed runs are included. For regular and biregular graphs, $m=nd/2$ is exact; for Erd\H{o}s--R\'enyi graphs, it is the expected edge count.}
    \label{fig:normalized-runtime}
\end{figure*}

The $O(\log n)$ trends of Hopcroft-Karp and Gabow are supported by theory.
Motwani~\cite{motwani1994average} and Bast et al.~\cite{bast2006matching} showed that random graphs usually have short maximum length augmenting paths  Specifically,~\cite{bast2006matching} showed that for an Erd\H{o}s-R\'enyi graph
with expected degree larger than a certain constant, with high probability, every non-maximum matching has an augmenting path 
of length $O(\log n)$. This implies a $O(m\log n)$ runtime for complete execution of both algorithms. To test this, we plot the normalized runtime, i.e.,
\[
\frac{\textbf{runtime}}{m\log n}
\]
against $n$ to check whether it remains roughly constant across all $n$. To see if the ratios are constants, we compute for each algorithm on each graph family
\[
\frac{\max_{n\ge10^3}\{\text{runtime}/(m\log n)\}}{\min_{n\ge 10^3}\{\text{runtime}/(m\log n)\}}.
\]
We restrict the analysis to \(n>10^3\) to reduce the influence of fixed JVM startup and warm-up overhead, which can dominate runtime measurements on smaller instances.
The results are presented in Figure \ref{fig:normalized-runtime} and Table \ref{tab:normalized-runtime-spread}. 

Though the random graph with fixed degree is generated by our modified configuration method (see Sec \ref{sec:input-graph}) and hence are not the same as Erd\H{o}s--R\'enyi graphs, our results still seem broadly consistent with the
existence of length $O(\log n)$ augmenting paths, as was shown for Erd\H{o}s--R\'enyi graphs by Motwani~\cite{motwani1994average} and by Bast \emph{et al.}~\cite{bast2006matching}.

\begin{itemize}
    \item The degree $3$ family, biregular, regular and Erd\H{o}s--R\'enyi graphs has significantly greater ratios, suggesting the maximum length augmenting path might not be $O(\log n)$ on those graphs. $d = 3$ is below Bast \emph{et al.}'s threshold, so this leaves open the possibility that there is a minimum degree required to ensure an  $O(\log n)$ maximum length augmenting path.  If true, this would contradict a conjecture of Bast \emph{et al.}~\cite{bast2006matching}.
    \item The degree $\log_2 n$ and $\sqrt n$ family, biregular, regular and Erd\H{o}s--R\'enyi graphs all have a ratio less than $2$, except for Hopcroft-Karp on degree-$\sqrt n$ biregular graphs. That means the runtime is close to $O(m\log n)$. 
\end{itemize}

The only exception is Hopcroft-Karp on degree $\sqrt n$ biregular graphs. The reason is that all Hopcroft-Karp runs on degree $\sqrt n$ biregular graphs have maximum length augmenting path $5$, and the number of phases is $O(1)$, meaning a total runtime of $O(m)$. For Hopcroft–Karp’s \(\sqrt n\)-degree family, the remaining sizes are \(10^4,10^5,10^6\), with medians 66.63, 41.40, and 43.48 ns/edge. Their max/min ratio is 1.61.

\begin{table}[t!]
    \centering
    \caption{Variation in runtime normalized by $m\ln n$. At each graph size, the normalized runtime is summarized by its median across graph instances. For each algorithm and instance family, max/min is the largest of these medians divided by the smallest over all available completed runs with $n>10^3$.}
    \label{tab:normalized-runtime-spread}
    \resizebox{0.95\columnwidth}{!}{\begin{tabular}{@{}llr@{}}
        \toprule
        Algorithm & Instance type & Max/min \\
        \midrule
        Gabow & Biregular, $d=3$ & 2.69 \\
         & Biregular, $d\approx\log_2 n$ & 1.36 \\
         & Erd\H{o}s--R\'enyi, $\mathbb{E}[d]=3$ & 4.11 \\
         & Erd\H{o}s--R\'enyi, $\mathbb{E}[d]\approx\log_2 n$ & 1.75 \\
         & Erd\H{o}s--R\'enyi, $\mathbb{E}[d]\approx\sqrt{n}$ & 1.17 \\
         & Regular, $d=3$ & 2.52 \\
         & Regular, $d\approx\log_2 n$ & 1.53 \\
        \addlinespace
        Hopcroft--Karp & Biregular, $d=3$ & 3.05 \\
         & Biregular, $d\approx\log_2 n$ & 1.31 \\
         & Biregular, $d\approx\sqrt{n}$ & 2.30 \\
        \bottomrule
    \end{tabular}}
\end{table}

\subsection{Adversarial Performance}
\label{sec:advperf}
Randomization substantially speeds up finding a large matching: Goel--Kapralov--Khanna and Dani--Hayes utilize a random walk to achieve a maximum or a matching of $\frac{n}{2}(1 - \frac{1}{d + 1})$ size in sublinear time. However, randomized algorithms do not consistently outperform deterministic ones on every instance if the goal is to find a true maximum matching. 

There exists an adversarial graph class that requires Dani--Hayes to spend in expectation $\exp(\Theta(\sqrt n\log n))$ time to find the first augmenting path, given a preexisting, adversarially constructed matching with size $\frac{n}{2}\left(1-\Theta\!\left(\frac1d\right)\right)$. See Appendix \ref{apd:dhadversary} for the construction.

Let $G_d$ be one such adversarial graph with degree $d$. From the construction, $G_d$ has $n=7d^2+3d-1=\Theta(d^2)$ vertices. An adversarial matching $M_d$ could be implanted into $G_d$, whose size is $ |M_d|=\frac{n-d+1}{2}
          =\frac{n}{2}\left(1-\Theta\!\left(\frac1d\right)\right).$
We generated $G_d$ for $d\in\{4,8,16,32,64\}$. 

For the planted experiment, each trial initialized Dani--Hayes with $M_d$ and
attempted exactly one augmentation, which was repeated five times on each graph instance. We report the median of runtime and operation counts from the five trials; they are not necessarily from the same trial.
Table~\ref{tab:dh-planted} reports the outcome of the planted-matching
experiment. $|P|$ denotes the length of the discovered
augmenting path. We track the number of random edge probes in each run.
Dani--Hayes completed the augmentation for $d=4$ and $d=8$,
but made no progress beyond $M_d$ within 300 seconds for $d\geq16$.
\begin{table*}[t]
\centering
\setlength{\belowcaptionskip}{6pt}
\caption{Dani--Hayes augmentation from the adversarial matching $M_d$.
Runtime and probe-count medians are computed independently over five seeded
trials. The symbol $>$ denotes a lower bound due to the 300-second timeout.}
\label{tab:dh-planted}
\small
\setlength{\tabcolsep}{6pt}
\begin{tabular}{@{}rrrccr@{}}
\toprule
$d$ & $n$ & $|M_d|$
    & Successes
    & Median time (s)
    & Median random probes \\
\midrule
 4 &   123 &    60 & $5/5$
   & $0.000656$
   & $2{,}678$ \\
 8 &   471 &   232 & $5/5$
   & $5.724856$
   & $129{,}694{,}433$ \\
16 &  1839 &   912 & $0/5$
   & $>300$
   & $>10{,}803{,}471{,}729$ \\
32 &  7263 &  3616 & $0/5$
   & $>300$
   & $>10{,}660{,}393{,}800$ \\
64 & 28863 & 14400 & $0/5$
   & $>300$
   & $>9{,}754{,}269{,}901$ \\
\bottomrule
\end{tabular}
\end{table*}

To distinguish between the role of the implanted matching and
the topology itself, Dani--Hayes and other deterministic algorithms are also run on $G_d$ without $M_d$. The results are presented in Table \ref{tab:dh-empty-comparison}. 
For each algorithm--instance pair, we select the median-ranked trial using
the same procedure as above. Runtime is the sum of the measured augmentation
times in that trial and excludes initialization.
We did not run Yuster's algorithm on this graph class, since it has $d < \sqrt n$, meaning that Yuster will directly call its base case, which is accomplished by Gabow.

\begin{table*}[t]
\centering
\setlength{\belowcaptionskip}{6pt}
\caption{Median matching quality and runtime when starting from the empty
matching on $G_d$. The symbol $>$ denotes a lower bound due to the
300-second timeout.}
\label{tab:dh-empty-comparison}
\small
\setlength{\tabcolsep}{5pt}
\begin{tabular}{@{}rrcrcrcr@{}}
\toprule
 & &
 \multicolumn{2}{c}{Dani--Hayes} &
 \multicolumn{2}{c}{Gabow} &
 \multicolumn{2}{c}{Edmonds} \\
\cmidrule(lr){3-4}
\cmidrule(lr){5-6}
\cmidrule(lr){7-8}
$d$ & $n$
    & Final/max. & Time (s)
    & Final/max. & Time (s)
    & Final/max. & Time (s) \\
\midrule
 4 &   123
   & $61/61$       & $0.000161$
   & $61/61$       & $0.001697$
   & $61/61$       & $0.000440$ \\
 8 &   471
   & $235/235$     & $0.014091$
   & $235/235$     & $0.008561$
   & $235/235$     & $0.012211$ \\
16 &  1839
   & $912/919$     & $>300$
   & $919/919$     & $0.051514$
   & $919/919$     & $0.144174$ \\
32 &  7263
   & $3600/3631$   & $>300$
   & $3631/3631$   & $0.288775$
   & $3631/3631$   & $2.453767$ \\
64 & 28863
   & $14343/14431$ & $>300$
   & $14431/14431$ & $2.748582$
   & $14431/14431$ & $52.066499$ \\
\bottomrule
\end{tabular}
\end{table*}

The adversarial topology substantially slows Dani--Hayes even without the
planted matching: for $d\geq16$, it fails to obtain a maximum matching
within the timeout. In contrast, Gabow and Edmonds find a maximum matching
on every tested instance. Together with the same-size random-graph
experiments, on which Dani--Hayes typically finishes quickly, these results
indicate that the topology itself contributes to the difficulty, while the
planted matching isolates and amplifies the hard augmentation.

\subsection{Discussion}

One of the key takeaways from our experiments is that sublinear time algorithms, specifically Dani--Hayes and Goel--Kapralov--Khanna, have the additional advantage of requiring significantly less memory than their counterparts. In particular, we ran into memory constraint issues before timeout issues when testing Gabow's and Yuster's algorithms on dense graphs. This obstacle is not unique to our implementation. In~\cite{ansaripour2024gabowscardinalitymatchingalgorithm}, they note that ``The space requirement of the program is enormous.'' Since Yuster's algorithm uses Gabow's as its base case, which occurs when $m \approx n^{3/2}$, and it is only interesting in the case where $m > n^{3/2}$, its space requirements severely limit its practicality. We still note that however~\cite{ansaripour2024gabowscardinalitymatchingalgorithm} is more memory-efficient compared to our implementation since it never explicitly constructs the auxiliary graph that is used in the second phase of Gabow's algorithm.

Furthermore, the two randomized algorithms only require very basic queries on the input graph: Goel--Kapralov--Khanna only queries for a random neighbor of a given vertex, and Dani--Hayes additionally queries whether a particular edge exists. Neither algorithm iterates over a set of edges, which allows both to potentially operate without first loading the entire input graph into memory.

Another takeaway for the fast randomized algorithms is that they appear promising for broader families of graphs than they were originally proven to work on. As discussed before, Goel--Kapralov--Khanna found matchings very close to optimal in experiments on non-regular bipartite graphs~\cite{panagiotasUcarBipartite}. Our results show that its non-bipartite counterpart Dani--Hayes also performs well beyond its theoretical guarantees. That is, it maintains a sublinear running time and finds \textit{perfect} matchings in Erd\H{o}s-R\'enyi random graphs and random regular graphs.

A major issue with both randomized algorithms is their inability to detect when the current matching is a maximum matching, except for the trivial case where fewer than 2 unmatched vertices remain (and thus the matching is perfect). Unless the input graph is guaranteed to have a perfect or nearly-perfect matching, both algorithms continue to run until terminated by some external trigger. Thus, in order for these algorithms to be made ready for real-world applications, an efficient stop condition or heuristic needs to be developed. In our experiments, we relied heavily on fixed timeouts, but several times we saw both algorithms exceed their time limit before achieving a maximum matching.

Unfortunately, since such algorithms are based on finding augmenting paths along random walks, they may not be well-suited for real-world graphs. For example, in social networks, where maximum matching is a natural, well-motivated problem to study, real-world datasets are highly irregular and contain many degree one vertices. When we start random walks, the stationary probability of being at such a vertex will be $\frac{1}{2m}$. In other words, we can expect a random walk-based algorithm to take linear time to find these vertices. Our experiments therefore focus on graphs more closely related to those that the algorithms have been proven to perform well on. We would have liked to test these algorithms on a relevant real-world graph dataset, but we were unable to source a graph that was large enough for the algorithms' performance differences to be clearly shown yet still approximately regular.

\section{Conclusion}

We developed a framework capable of generating input graphs of various types for both bipartite and general maximum cardinality matching. Using this framework, we experimented on several algorithms and observed behavior that supports the theory and, in some cases, goes beyond what has been formally proven. Although our experiments are not exhaustive of all graph classes or matching algorithms, this helps us gain insight into which maximum matching algorithms perform better in which scenarios. We highlight some of our main findings below.


The new randomized approaches, presented by Goel et al.~\cite{gkk}, and Dani and Hayes~\cite{dani2025sublinear}, proved to be very promising on their intended inputs, meeting or exceeding the performance of classical deterministic algorithms beyond the theoretical approximation ratio, though their augmenting paths tend to be much longer. The results from Dani--Hayes on Erd\H{o}s--R\'enyi graphs shows that the approaches can even succeed beyond the confines of $d$-regularity for which they were designed.

However, a couple of core issues currently restrict these algorithms from being deployed in wider settings. The primary hurdle that needs to be addressed is a method to efficiently detect when a maximum matching has been reached in order to terminate the algorithm; this is essential for these algorithms to be used in any practical workload. Additionally, adversarial graphs could be designed to slow the Dani--Hayes algorithm, implying a limitation of random walks for solving maximum cardinality matching. Nonetheless, for purposes that require a large matching with a predefined size threshold, it is clear that randomized approaches already have significant merit.

Our work facilitates future work that can be done on investigating hybrid algorithms. For instance, once Dani--Hayes reaches its guaranteed matching size, one could seed a deterministic algorithm with the resulting matching and run it to completion, which could potentially be faster than either algorithm on its own. One could also try to show that either a randomized algorithm gives a large enough matching in reasonable time, or the particular input is easy for a deterministic algorithm.

\section{Declarations}

\subsection{Artificial Intelligence}

Artificial intelligence systems were used in conducting this research in the following ways:
\begin{itemize}
    \item implementing, debugging, and optimizing matching algorithms
    \item generating charts from the data that was collected
    \item searching for and summarizing related research literature
\end{itemize}
All uses of artificial intelligence were carefully reviewed by humans before inclusion in our research.
The authors assume responsibility for all presented content.

\bibliographystyle{plain}
\bibliography{references}

\clearpage
\appendix
\section{Curve Fit Results for Maximum Path Length}
\label{apd:curvefitres}

\begin{center}
\captionof{table}{Descriptive fits to the per-size median maximum length of an augmenting path used during execution. For each algorithm and instance family, the lower-BIC candidate among $a n^k+b$ and $a\ln n+b$ is reported. Coefficients are shown to 12 significant digits, and $R^2$ is computed on the original path-length scale.}
\label{tab:longest-path-curve-fits}

\resizebox{0.95\columnwidth}{!}{%
\begin{tabular}{@{}lllr@{}}
        \toprule
        Algorithm & Instance type & Fitted equation & $R^2$ \\
        \midrule
        Dani--Hayes & Biregular, $d=3$ & $y = 5.12069152345n^{0.519604849083} - 109.399140329$ & 1.000 \\
         & Biregular, $d\approx\log_2 n$ & $y = 3.17097885685n^{0.530211972244} - 20.0555026282$ & 1.000 \\
         & Biregular, $d\approx\sqrt{n}$ & $y = 2.56491284976n^{0.555969796375} - 6.98794147977$ & 1.000 \\
         & Erd\H{o}s--R\'enyi, $\mathbb{E}[d]\approx\sqrt{n}$ & $y = 2.40522760531n^{0.550243784506} - 5.6903743773$ & 1.000 \\
         & Regular, $d=3$ & $y = 3.20498233326n^{0.54491933178} + 0.722669886105$ & 1.000 \\
         & Regular, $d\approx\log_2 n$ & $y = 4.73858726004n^{0.504150624393} - 102.312941909$ & 1.000 \\
         & Regular, $d\approx\sqrt{n}$ & $y = 3.03182176915n^{0.533675265139} - 15.6409904677$ & 1.000 \\
        \addlinespace
        Hopcroft--Karp & Biregular, $d=3$ & $y = 2.93665792852\ln n - 5.42857147157$ & 0.996 \\
         & Biregular, $d\approx\log_2 n$ & $y = 0.589399652805\ln n + 1.57142858087$ & 0.921 \\
         & Biregular, $d\approx\sqrt{n}$ & $y = 0.248168274246\ln n + 2.33333334647$ & 0.429 \\
        \addlinespace
        Edmonds & Biregular, $d=3$ & $y = 2.6802173772\ln n - 5.26666668825$ & 0.996 \\
         & Biregular, $d\approx\log_2 n$ & $y = 0.545970204955\ln n + 1.26666667259$ & 0.943 \\
         & Biregular, $d\approx\sqrt{n}$ & $y = 0.124084136683\ln n + 1.66666667433$ & 0.429 \\
         & Erd\H{o}s--R\'enyi, $\mathbb{E}[d]=3$ & $y = 25.2009874178n^{0.149637671265} - 36.9466429086$ & 0.973 \\
         & Erd\H{o}s--R\'enyi, $\mathbb{E}[d]\approx\log_2 n$ & $y = 0.545970203743\ln n + 2.60000001684$ & 0.864 \\
         & Erd\H{o}s--R\'enyi, $\mathbb{E}[d]\approx\sqrt{n}$ & $y = -0.0248168282567\ln n + 4.20000000341$ & 0.010 \\
         & Regular, $d=3$ & $y = 3.3006380601\ln n - 5.93333331562$ & 0.984 \\
         & Regular, $d\approx\log_2 n$ & $y = 0.471519723765\ln n + 2.19999999565$ & 0.938 \\
         & Regular, $d\approx\sqrt{n}$ & $y = 0.0868588963807\ln n + 2.8$ & 0.125 \\
        \addlinespace
        Goel--Kapralov--Khanna & Biregular, $d=3$ & $y = 3.20314789448n^{0.546568097917} + 52.5184367839$ & 1.000 \\
         & Biregular, $d\approx\log_2 n$ & $y = 3.46919243372n^{0.525661455058} - 29.1464195912$ & 1.000 \\
         & Biregular, $d\approx\sqrt{n}$ & $y = 2.89810777681n^{0.534540323415} - 13.8390381293$ & 1.000 \\
        \addlinespace
        Gabow & Biregular, $d=3$ & $y = 2.68021737403\ln n - 4.6$ & 0.992 \\
         & Biregular, $d\approx\log_2 n$ & $y = 0.403273447482\ln n + 3$ & 0.880 \\
         & Erd\H{o}s--R\'enyi, $\mathbb{E}[d]=3$ & $y = 33.7980542578n^{0.13630063034} - 47.8888110554$ & 0.994 \\
         & Erd\H{o}s--R\'enyi, $\mathbb{E}[d]\approx\log_2 n$ & $y = 0.545970203743\ln n + 2.60000001684$ & 0.864 \\
         & Erd\H{o}s--R\'enyi, $\mathbb{E}[d]\approx\sqrt{n}$ & $y = 5.55111512313\times 10^{-17}\ln n + 3.4$ & 0.000 \\
         & Regular, $d=3$ & $y = 2.63058372131\ln n - 2.86666668179$ & 0.995 \\
         & Regular, $d\approx\log_2 n$ & $y = 0.434294481903\ln n + 3$ & 0.875 \\
        \addlinespace
        Yuster & Biregular, $d=3$ & $y = 2.68021737403\ln n - 4.6$ & 0.992 \\
         & Biregular, $d\approx\log_2 n$ & $y = 0.446702896811\ln n + 2.73333332387$ & 0.868 \\
         & Erd\H{o}s--R\'enyi, $\mathbb{E}[d]\approx\log_2 n$ & $y = 0.248168272661\ln n + 6.33333335519$ & 0.107 \\
         & Regular, $d=3$ & $y = 2.63058372131\ln n - 2.86666668179$ & 0.995 \\
         & Regular, $d\approx\log_2 n$ & $y = 0.521153378448\ln n + 2.46666666534$ & 0.922 \\
        \bottomrule
    \end{tabular}}
\end{center}

\section{Dani--Hayes Adversarial Graph Construction}
\label{apd:dhadversary}

Let $d\ge 4$ be even and put
\[
    \ell=\frac d2.
\]
We construct a $d$-regular graph $G_d$ and a planted matching $M_d$.

\paragraph{Shared-neighborhood core.}
Let
\begin{align*}
    S&=\{s_1,\dots,s_{d-1}\},\\
    A&=\{a_1,\dots,a_d\},\\
    B&=\{b_1,\dots,b_d\}.
\end{align*}
The vertices of $S$ are free.  Add every edge between $S$ and $A$.  Put the
edges $a_jb_j$ in $M_d$ for $1\le j\le d$.  Then each $a_j$ already has degree
$d$: it has $d-1$ neighbors in $S$ and one matched neighbor $b_j$.  The marked
set behind every free vertex is the same set $B$.

\paragraph{Corridors.}
For each corridor index $j\in[d]$ and each layer $1\le i\le \ell$, create two
vertices $I_i^j$ and $O_i^j$, and put $I_i^jO_i^j$ in $M_d$.  Add the following
non-matching edges.
\begin{itemize}
    \item Entry edges $b_jI_1^j$ for every $j\in[d]$.
    \item Forward edges $O_i^jI_{i+1}^j$ for every $j\in[d]$ and
    $1\le i<\ell$.
    \item Back edges from $O_i$ to $I_{i-1}$ for every $2\le i\le \ell$:
    using indices modulo $d$, join each $O_i^j$ to
    \[
        I_{i-1}^{j}, I_{i-1}^{j+1},\dots,I_{i-1}^{j+d-3}.
    \]
    Thus each $O_i^j$ has $d-2$ back edges, and each vertex in
    $I_{i-1}$ receives $d-2$ back edges.
    \item Terminal edges $O_\ell^{2r-1}O_\ell^{2r}$ for
    $1\le r\le d/2$.
\end{itemize}
An augmenting path can enter a corridor through some $b_jI_1^j$.  To reach a
different free vertex it must get to the terminal layer, cross one terminal
edge, and then traverse the paired corridor in reverse.

\begin{figure*}[!t]
    \centering
    \includegraphics[
        width=\textwidth,
        height=0.4\textheight,
        keepaspectratio
    ]{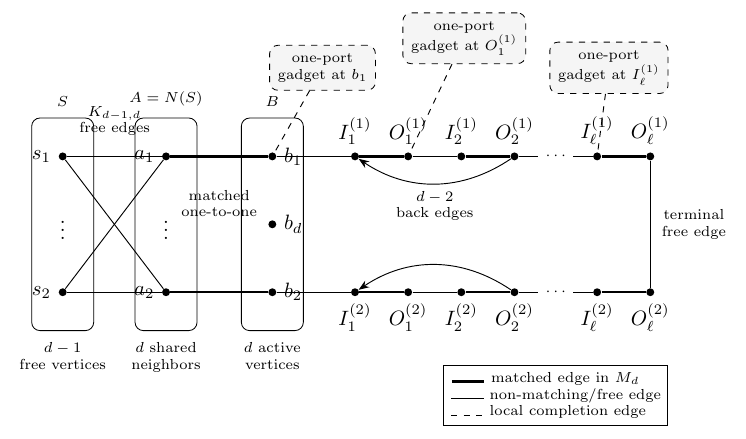}
    \caption{The corrected hard residual configuration. Only two of the $d$
    active corridors are drawn. Every dashed gadget is fresh and disjoint from
    all other gadgets.}
    \label{fig:dh-hard}
\end{figure*}

\paragraph{One-port degree-completion gadgets.}
The only remaining deficient vertices are
\[
    b_j,\qquad O_1^j,\qquad I_\ell^j\qquad (j\in[d]),
\]
and each needs $d-2$ additional non-matching incident edges.  Since $d$ is
even, write $q=(d-2)/2$.  For each deficient boundary vertex $x$, attach a
fresh gadget $H_x$ as follows.

Create two sets
\[
    L_x=\{L_1,\dots,L_d\},\qquad R_x=\{R_1,\dots,R_d\}.
\]
Start with $K_{d,d}$ between $L_x$ and $R_x$, delete the $q$ independent edges
$L_rR_r$ for $1\le r\le q$, and add the $2q=d-2$ boundary edges
\[
    xL_r,\ xR_r\qquad (1\le r\le q).
\]
Put the shifted perfect matching
\[
    L_iR_{i+1}\quad (1\le i<d),\qquad L_dR_1
\]
inside $M_d$.  None of these shifted matching edges was deleted.

Every gadget is one-port: it touches the rest of the graph only through its
own boundary vertex $x$.  Different deficient vertices receive disjoint
gadgets.  Hence these gadgets cannot create an alternating shortcut between
corridors.

\begin{lemma}
For every even $d\ge 4$, the graph $G_d$ is $d$-regular and $M_d$ is a valid
matching that leaves exactly the $d-1$ vertices of $S$ free.
\end{lemma}
\begin{proof}
Vertices in $S$ have degree $d$ because they are adjacent to all vertices of
$A$.  Each $a_j$ has degree $d-1$ into $S$ plus the matched edge $a_jb_j$.
Each $b_j$ has one matched edge to $a_j$, one entry edge to $I_1^j$, and
$d-2$ edges to its local gadget.

The corridor degrees are also $d$.  The vertex $O_1^j$ has one matched edge,
one forward edge, and $d-2$ local gadget edges.  The vertex $I_\ell^j$ has one
matched edge, one incoming forward edge, and $d-2$ local gadget edges.  Every
interior corridor vertex has one matched edge, one forward or incoming-forward
edge, and $d-2$ back edges.  At $O_\ell^j$, the forward edge is replaced by the
terminal edge.

Inside a local gadget, a vertex incident to a deleted $K_{d,d}$ edge has
internal degree $d-1$ and regains degree $d$ through its boundary edge to $x$;
all other gadget vertices have degree $d$ already.  The matching edges
$a_jb_j$, $I_i^jO_i^j$, and the shifted gadget matchings are vertex-disjoint
and cover every vertex except $S$.
\end{proof}

\paragraph{Size.}
The core and corridors use
\[
    (d-1)+2d+2d\ell=d^2+3d-1
\]
vertices.  There are $3d$ local gadgets, each with $2d$ vertices, so
\[
    n=\abs{V(G_d)}=7d^2+3d-1=\Theta(d^2).
\]
The planted matching leaves $d-1= \approx n / 7 (d + 1)= \Theta(n/(d+1))$ free vertices, which is on the
same order as the Dani--Hayes threshold.  Since $n$ is odd for even $d$, a
maximum matching leaves one vertex unmatched; the terminally paired corridors
provide augmenting paths that can match the free vertices down to that final
one.

Consider the most favorable possible projection after the walk has entered a
corridor.  A local gadget is contracted to an immediate self-loop at its
boundary vertex.  This only accelerates the walk, since a one-port gadget has
no exit to any other corridor.

Let $h_i$ be the expected number of random-neighbor choices needed to reach a
terminal edge, starting from a vertex in layer $O_i$.  At a matched vertex
$O_i$, the matching edge is not a legal alternating choice, so there are
$d-1$ relevant non-matching choices.  At $O_1$, exactly one choice moves
forward to $I_2$ and $d-2$ choices go into the local gadget.  For
$2\le i<\ell$, exactly one choice moves forward to $I_{i+1}$ and $d-2$ choices
move backward to $I_{i-1}$.  At $O_\ell$, the one forward choice is terminal.
Therefore
\[
\begin{cases}
    h_1 = 1 + \frac{d-2}{d-1}h_1 + \frac{1}{d-1}h_2,\\[4pt]
    h_i = 1 + \frac{d-2}{d-1}h_{i-1} + \frac{1}{d-1}h_{i+1},
        & 2\le i<\ell,\\[4pt]
    h_\ell = 1 + \frac{d-2}{d-1}h_{\ell-1}.
\end{cases}
\]
Equivalently, set $h_{\ell+1}=0$ and use the middle recurrence up to
$i=\ell$.  Solving gives
\[
    h_1
    =
    \frac{d-1}{(d-3)^2}\left((d-2)^{\ell+1}-(d-2)\right)
    -\frac{\ell(d-1)}{d-3}.
\]
Thus
\[
    h_1=(d-2)^{\Theta(d)}=
    \exp(\Theta(d\log d))=
    \exp(\Theta(\sqrt n\log n)).
\]

\begin{theorem}
For every even $d\ge 4$, the construction above is a fully specified
$d$-regular residual graph class.  In the optimistic projected walk, reaching
the terminal layer from $O_1$ takes
$\exp(\Theta(d\log d))=\exp(\Theta(\sqrt n\log n))$ random-neighbor choices in
expectation.

\end{theorem}

\end{document}

%% file: algtable.tex
\begin{table*}[t!h]
\centering
\caption{Overview of the Evaluated Matching Algorithms}
\label{tab:algorithm-comparison}
\renewcommand{\arraystretch}{1.3} 
\begin{tabular}{|l|p{4.5cm}|p{2cm}|p{2.8cm}|p{2cm}|}
\hline
\textbf{Algorithm} & \textbf{Approach} & \textbf{Input Graph} & \textbf{Output} & \textbf{Running Time} \\ 
\hline
Edmonds \cite{edmonds1965paths} & Blossom shrinking & General & Max Cardinality & $O(mn^2)$ \\ \hline
Hopcroft-Karp \cite{hopcroft1973maximum} & BFS/DFS paths & Bipartite & Max Cardinality & $O(m\sqrt{n})$ \\ \hline
Gabow \cite{gabow2017weighted} & Blossoms + dual adjustment & General & Max Cardinality & $O(m\sqrt{n})$ \\ \hline
Yuster \cite{yuster2013regularMatching} & Recursive degree reduction & (Almost) Regular & Max Cardinality & $O(n^2 \log n)$ \\ \hline
Goel et al. \cite{gkk} & Random walks & Bipartite Regular & Perfect & $O(n \log n)$ \\ \hline
Dani-Hayes \cite{dani2025sublinear}& Random alternating paths &  $d$-Regular & $(1-\frac{1}{d+1})$-perfect & $O(n \log n)$ \\ 
\hline
\end{tabular}
\end{table*}

%% file: configmodelalgo.tex
\begin{algorithm}[!h]
\caption{Generating regular graphs using the configuration model}\label{alg:cap}

\begin{algorithmic}[1]

\Procedure{GenerateGraph}{$n$, \textit{degrees}}
    \State{$stubs \gets ()$}
    \For{$v \gets 1$ to $n$}
        \For{$i \gets 1$ to $\textit{degrees}[v]$}
            \State{$\textit{stubs}.\Call{Append}{v}$}
        \EndFor
    \EndFor
    \\
    \State{$G \gets \text{empty graph}$}
    \While{$\textit{stubs} \neq ()$}
        \State{\Call{Shuffle}{$\textit{stubs}$}}
        \State{$\textit{conflicts} \gets ()$}
        \\
        \While{$\textit{stubs} \neq ()$}
            \State{$v1 \gets \textit{stubs}.\Call{Pop}{}$}
            \State{$v2 \gets \textit{stubs}.\Call{Pop}{}$}
            \\
            \If{$v1 \neq v2 \And{} (v1, v2) \notin G$}
                \State{G.\Call{AddEdge}{v1, v2}}
                \State{\Continue}
            \EndIf
            \\
            \State{$w1 \gets \Call{RandomVertex}{n}$}
            \State{$w2 \gets G.\Call{RandomNeighbor}{w1}$}
            \If{$\{v1, v2\} \cap \{w1, w2\} \neq \emptyset$}
                \State{$\textit{conflicts}.\Call{AppendAll}{v1, v2}$}
                \State{\Continue}
            \EndIf
            \\
            \If{$\{(v1, w1), (v2, w2)\} \not\subset G$}
                \State{$G.\Call{RemoveEdge}{w1, w2}$}
                \State{$G.\Call{AddEdge}{v1, w1}$}
                \State{$G.\Call{AddEdge}{v2, w2}$}
            \ElsIf{$\{(v1, w2), (v2, w1)\} \not\subset G$}
                \State{$G.\Call{RemoveEdge}{w1, w2}$}
                \State{$G.\Call{AddEdge}{v1, w2}$}
                \State{$G.\Call{AddEdge}{v2, w1}$}
            \Else
                \State{$\textit{conflicts}.\Call{AppendAll}{v1, v2}$}
            \EndIf
        \EndWhile
        \\
        \State{$\textit{stubs} \gets \textit{conflicts}$}
    \EndWhile
    \\
    \Return{$G$}
\EndProcedure

\end{algorithmic}

\end{algorithm}